\documentclass[11pt,letterpaper]{article}
\usepackage[margin=1in]{geometry}
\usepackage[T1]{fontenc}
\usepackage{tgtermes}
\usepackage{mathtools}
\usepackage{amsthm}
\usepackage{amssymb}
\usepackage{graphicx}
\usepackage{caption}
\usepackage[bookmarksnumbered,hidelinks]{hyperref}

\usepackage{aliascnt}
\usepackage[nameinlink,capitalize,noabbrev]{cleveref}
\usepackage{microtype}
\usepackage{booktabs}
\usepackage{tikz}
\usepackage{float}
\usepackage{placeins}
\usepackage{flafter}
\usepackage{needspace}
\usetikzlibrary{arrows.meta,calc,positioning,fit,decorations.pathreplacing,decorations.markings}
\newenvironment{paperdiagram}{%
  \begingroup
  \let\scriptsize\normalsize
  \let\small\normalsize
  \begin{tikzpicture}%
}{\end{tikzpicture}\endgroup}
\providecommand{\Description}[1]{}

\allowdisplaybreaks
\newtheorem{theorem}{Theorem}[section]
\newaliascnt{lemma}{theorem}
\newtheorem{lemma}[lemma]{Lemma}
\aliascntresetthe{lemma}
\newaliascnt{corollary}{theorem}
\newtheorem{corollary}[corollary]{Corollary}
\aliascntresetthe{corollary}
\theoremstyle{remark}

\crefname{lemma}{Lemma}{Lemmas}
\Crefname{lemma}{Lemma}{Lemmas}
\crefname{corollary}{Corollary}{Corollaries}
\Crefname{corollary}{Corollary}{Corollaries}

\newcommand{\OPT}{\mathrm{OPT}}

\newcommand{\SC}{\mathrm{SC}}
\newcommand{\supp}{\operatorname{supp}}
\newcommand{\ind}{\mathbf{1}}

\title{An \texorpdfstring{$O(\log\log n)$}{O(log log n)} Upper Bound on the Price of Stability for Undirected Multicast Shapley Games}

\author{%
  \begin{tabular}{@{}c@{\hspace{2em}}c@{}}
    Jingyuan Huang\textsuperscript{1} & Yang Yuan\textsuperscript{1,2}\\[0.2em]
    \small\href{mailto:huangjy25@mails.tsinghua.edu.cn}{\texttt{huangjy25@mails.tsinghua.edu.cn}} &
    \small\href{mailto:yuanyang@tsinghua.edu.cn}{\texttt{yuanyang@tsinghua.edu.cn}}
  \end{tabular}\\[1.3em]
  \normalsize\textsuperscript{1}Institute for Interdisciplinary Information Sciences,\\
  \normalsize Tsinghua University\\[0.15em]
  \normalsize\textsuperscript{2}Shanghai QiZhi Institute
}
\hypersetup{pdfauthor={Jingyuan Huang and Yang Yuan}}
\date{}

\begin{document}

\hypersetup{pageanchor=false}
\begin{titlepage}
\maketitle
\thispagestyle{empty}
\renewenvironment{abstract}{\begin{center}\bfseries\abstractname\end{center}\noindent\ignorespaces}{\par}

\begin{abstract}
Undirected Shapley network design games consider the following problem. Each user has a source and a destination in an undirected graph, and they should choose a path from their source to their destination. Each edge has a cost, which is divided equally among the users whose paths contain it. The total network cost counts each used edge once. A central planner would choose paths to minimize this total cost, whereas each user seeks to minimize their own payment. These goals can lead to different choices: a user may lower their payment by switching paths even when the switch raises the total network cost. A routing is a Nash equilibrium if no user can lower their payment by changing their path alone. The price of stability compares the cheapest Nash equilibrium with the social optimum.

We study a classical setting of these games, known as multicast. In this setting, all users have the same destination. In 2009, Li proved an $O\left(\tfrac{\log n}{\log\log n}\right)$ upper bound on the price of stability for games with $n$ users. This has remained the best general upper bound, and we improve it to $O(\log\log n)$, which is an exponential improvement. We obtain this bound using a \emph{load-range decomposition}, which divides edges into several ranges according to their numbers of users.
\end{abstract}

\end{titlepage}
\hypersetup{pageanchor=true}

\section{Introduction}
\label{sec:intro}

Undirected Shapley network design games consider the following problem. Each user has a source and a destination in an undirected graph, and they should choose a path from their source to their destination. Each edge has a construction cost. When several users' paths use the same edge, that edge is built only once, and its users divide its cost equally. Sharing an edge can therefore lower the payment of each user who pays for it.

However, the users and a central planner may prefer different routings. The planner counts each used edge once and seeks to minimize the total network cost; a routing with the smallest total cost is a \emph{social optimum}. Each user instead pays only their own shares along their path. They may therefore find a cheaper path by joining edges that already have many users. Such a change lowers the user's payment, but it may increase the total network cost. A routing is a \emph{Nash equilibrium} if no user can lower their payment by changing their path alone. The social optimum need not satisfy this condition. The \emph{price of stability} compares the cheapest Nash equilibrium with the social optimum and measures how much extra network cost may be needed for a Nash equilibrium.

We study a classical setting of the game, known as \emph{multicast}. In this setting, all users have the same destination. Formally, let $G=(V,E)$ be a finite undirected graph with a nonnegative cost $c_e$ on each edge $e$. There are $n$ players. Player $i$ chooses a simple path $P_i$ from their source $s_i$ to the common destination $t$, called the \emph{sink}. We assume that a path from each source to $t$ exists. The collection $P=(P_1,\ldots,P_n)$ is a routing, also called a \emph{path profile}. If $k$ players use edge $e$, each pays $c_e/k$ for that edge. A player's payment is the sum of these shares along their path.

We write $\SC(P)$ for the total cost of the edges used by $P$, counting each edge once. The social optimum minimizes $\SC(P)$ over all path profiles. Its used edges connect every source to $t$. Since edge costs are nonnegative, an optimum can be chosen as a minimum-cost tree connecting all sources to $t$. We fix one such tree $T^\star$ and write $\OPT$ for its cost.

\Cref{fig:stability-example} gives a two-player example. The edge labels are construction costs; gray dashed edges are unused. In the optimal routing on the left, both players use the edge $s_1t$, so player 1 pays $3/2$ and player 2 pays $2+3/2$. However, player 2 can lower their payment to $3$ by switching to the direct edge $s_2t$, even though this switch raises the total network cost from $5$ to $6$. The routing on the right is a Nash equilibrium: either player would pay $2+3/2>3$ by changing their path. It is the only Nash equilibrium, so the price of stability in this example is $6/5$.

\begingroup
\setlength{\intextsep}{4pt plus 2pt minus 2pt}
\begin{figure}[!htbp]
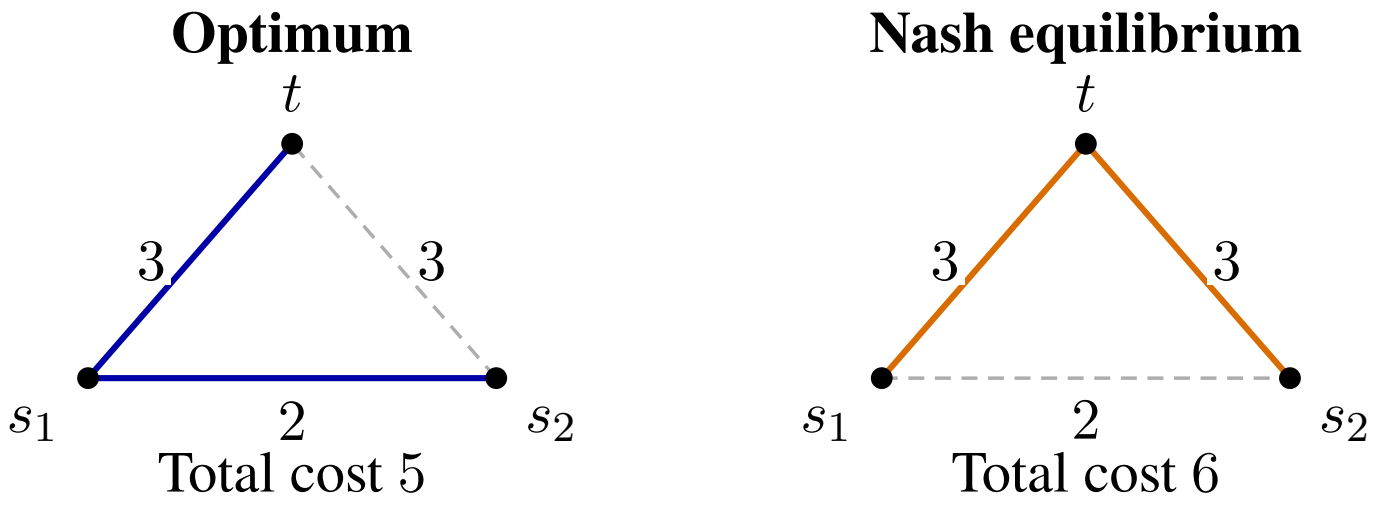

  \centering
  \captionsetup{skip=4pt}
  \begin{paperdiagram}[
      x=1cm,y=1cm,
      every node/.style={font=\scriptsize},
      stability vertex/.style={circle,fill=black,inner sep=1.45pt},
      stability optimum/.style={draw=blue!65!black,line width=1.15pt,line cap=round},
      stability nash/.style={draw=orange!85!black,line width=1.15pt,line cap=round},
      stability unused/.style={draw=black!32,line width=.65pt,densely dashed},
      stability cost/.style={text=black,fill=white,inner sep=1pt}
    ]
    \begin{scope}
      \coordinate (opt-s1) at (-1.35,0);
      \coordinate (opt-s2) at (1.35,0);
      \coordinate (opt-t) at (0,1.55);
  
      \node[font=\small\bfseries] at (0,2.25) {Optimum};
      \draw[stability optimum] (opt-s1)--(opt-t)
        node[midway,left=3pt,stability cost] {$3$};
      \draw[stability unused] (opt-s2)--(opt-t)
        node[midway,right=3pt,stability cost] {$3$};
      \draw[stability optimum] (opt-s1)--(opt-s2)
        node[midway,below=3pt,stability cost] {$2$};
  
      \node[stability vertex,label=below left:$s_1$] at (opt-s1) {};
      \node[stability vertex,label=below right:$s_2$] at (opt-s2) {};
      \node[stability vertex,label=above:$t$] at (opt-t) {};
      \node at (0,-.62) {Total cost $5$};
    \end{scope}
  
    \begin{scope}[xshift=5.25cm]
      \coordinate (nash-s1) at (-1.35,0);
      \coordinate (nash-s2) at (1.35,0);
      \coordinate (nash-t) at (0,1.55);
  
      \node[font=\small\bfseries] at (0,2.25) {Nash equilibrium};
      \draw[stability nash] (nash-s1)--(nash-t)
        node[midway,left=3pt,stability cost] {$3$};
      \draw[stability nash] (nash-s2)--(nash-t)
        node[midway,right=3pt,stability cost] {$3$};
      \draw[stability unused] (nash-s1)--(nash-s2)
        node[midway,below=3pt,stability cost] {$2$};
  
      \node[stability vertex,label=below left:$s_1$] at (nash-s1) {};
      \node[stability vertex,label=below right:$s_2$] at (nash-s2) {};
      \node[stability vertex,label=above:$t$] at (nash-t) {};
      \node at (0,-.62) {Total cost $6$};
    \end{scope}
  \end{paperdiagram}
  \caption{An optimal routing need not be a Nash equilibrium.}
  \Description{The same three-vertex network under two routings. The optimum uses edges of costs three and two and has total cost five. The Nash equilibrium uses both cost-three edges and has total cost six.}
  \label{fig:stability-example}
\end{figure}
\endgroup

The central question is how much more the cheapest Nash equilibrium can cost than the social optimum. \cite{AnshelevichEtAl2008} proved an $O(\log n)$ upper bound on the price of stability. Li improved this bound to $O(\log n/\log\log n)$~\cite{Li2009}. We prove the following stronger bound.

\begin{theorem}[Main theorem]
\label{thm:main}
\label{thm:informal}
Every undirected multicast Shapley network design game with $n$ players admits a Nash equilibrium $P$ satisfying
\[
 \SC(P)=O(\log\log n)\OPT.
\]
Thus the price of stability is $O(\log\log n)$.
\end{theorem}

\begin{figure}[!htbp]
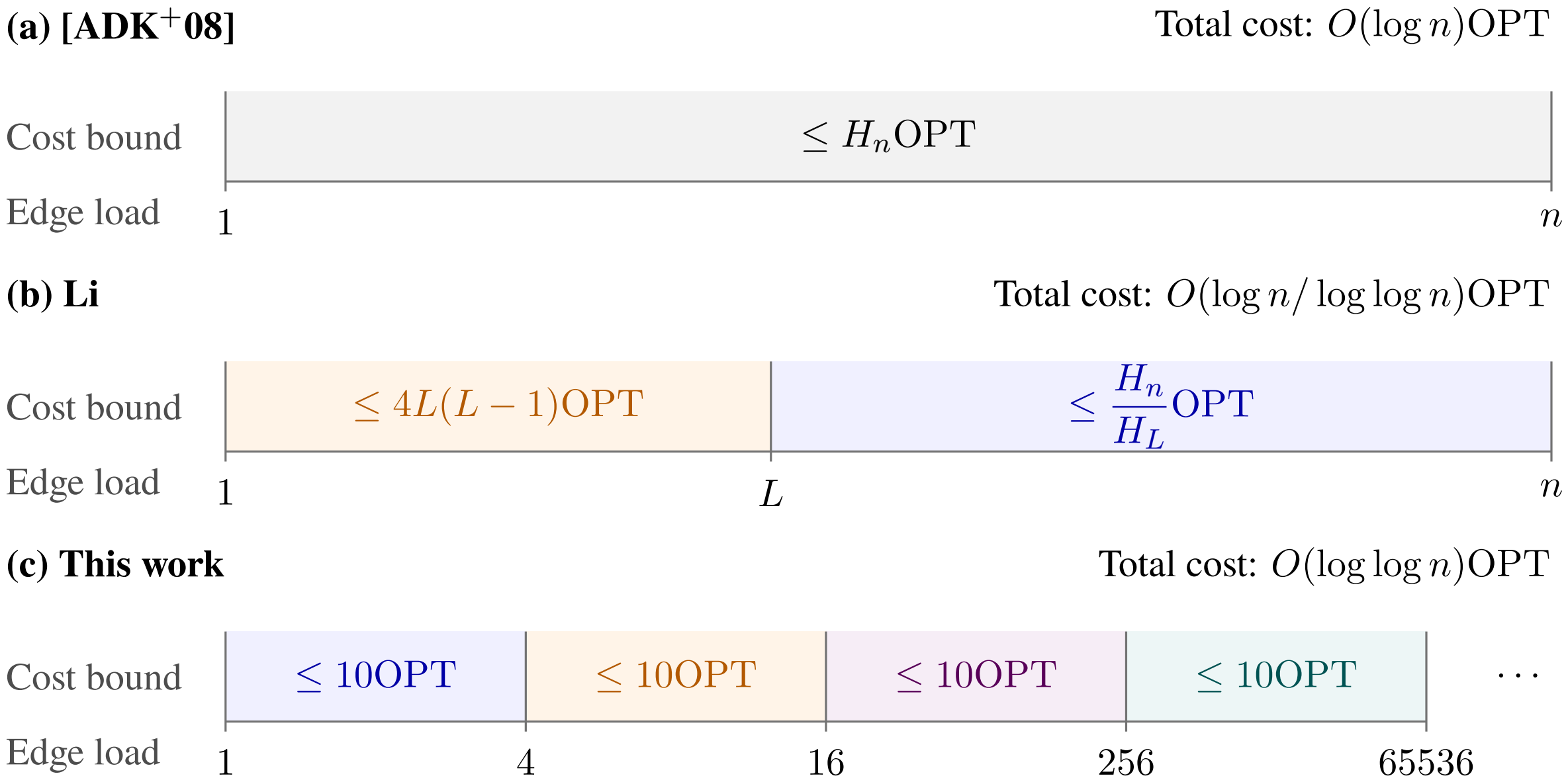

  \centering
  \begin{paperdiagram}[
      x=1cm,y=1cm,every node/.style={font=\normalsize},
      boundary/.style={below=4pt,inner sep=1pt},
      method/.style={anchor=west,font=\bfseries\normalsize,inner sep=0pt},
      total/.style={anchor=east,inner sep=0pt},
      axislabel/.style={anchor=west,text=black!70,inner sep=0pt},
      cost/.style={inner sep=2pt}
    ]
    \begin{scope}[yshift=5.4cm]
      \node[method] at (0,1.55) {(a) \cite{AnshelevichEtAl2008}};
      \node[total] at (15.45,1.55) {Total cost: $O(\log n)\OPT$};
      \node[axislabel] at (0,.45) {Cost bound};
      \node[axislabel] at (0,-.34) {Edge load};
      \fill[black!5] (2.2,0) rectangle (15.45,.9);
      \draw[black!55,line width=.6pt] (2.2,0)--(15.45,0);
      \foreach \x/\value in {2.2/1,15.45/n} {
        \draw[black!55,line width=.6pt] (\x,-.10)--(\x,.9);
        \node[boundary] at (\x,-.10) {$\value$};
      }
      \node[cost] at (8.825,.45) {$\le H_n\OPT$};
    \end{scope}

    \begin{scope}[yshift=2.7cm]
      \node[method] at (0,1.55) {(b) Li};
      \node[total] at (15.45,1.55) {Total cost: $O(\log n/\log\log n)\OPT$};
      \node[axislabel] at (0,.45) {Cost bound};
      \node[axislabel] at (0,-.34) {Edge load};
      \fill[orange!9] (2.2,0) rectangle (7.65,.9);
      \fill[blue!6] (7.65,0) rectangle (15.45,.9);
      \draw[black!55,line width=.6pt] (2.2,0)--(15.45,0);
      \foreach \x/\value in {2.2/1,7.65/L,15.45/n} {
        \draw[black!55,line width=.6pt] (\x,-.10)--(\x,.9);
        \node[boundary] at (\x,-.10) {$\value$};
      }
      \node[cost,text=orange!70!black] at (4.925,.45) {$\le 4L(L-1)\OPT$};
      \node[cost,text=blue!65!black] at (11.55,.45) {$\le\displaystyle\frac{H_n}{H_L}\OPT$};
    \end{scope}

    \node[method] at (0,1.55) {(c) This work};
    \node[total] at (15.45,1.55) {Total cost: $O(\log\log n)\OPT$};
    \node[axislabel] at (0,.45) {Cost bound};
    \node[axislabel] at (0,-.34) {Edge load};
    \fill[blue!6] (2.2,0) rectangle (5.2,.9);
    \fill[orange!9] (5.2,0) rectangle (8.2,.9);
    \fill[violet!7] (8.2,0) rectangle (11.2,.9);
    \fill[teal!7] (11.2,0) rectangle (14.2,.9);
    \draw[black!55,line width=.6pt] (2.2,0)--(14.2,0);
    \foreach \x/\value in {2.2/1,5.2/4,8.2/16,11.2/256,14.2/65536} {
      \draw[black!55,line width=.6pt] (\x,-.10)--(\x,.9);
      \node[boundary] at (\x,-.10) {$\value$};
    }
    \node[cost,text=blue!65!black] at (3.7,.45) {$\le10\OPT$};
    \node[cost,text=orange!70!black] at (6.7,.45) {$\le10\OPT$};
    \node[cost,text=violet!70!black] at (9.7,.45) {$\le10\OPT$};
    \node[cost,text=teal!65!black] at (12.7,.45) {$\le10\OPT$};
    \node[cost] at (15.15,.45) {$\cdots$};
  \end{paperdiagram}
  \caption{Cost bounds for edges in each load range. Adding the bounds in a row gives its total cost bound; in (b), $L$ is chosen to balance the two terms. In (c), the new potential bound gives a cost bound of $10\OPT$ for each range, and only $O(\log\log n)$ ranges contain loads up to $n$.}
  \Description{Each panel has a separate method and total-cost header. Colored bands contain the cost bounds, with edge-load tick labels below them. The analysis of Anshelevich, Dasgupta, Kleinberg, Tardos, Wexler, and Roughgarden treats loads from one to n as one range with cost at most H n times OPT. Li splits at L: loads below L cost at most four L times L minus one times OPT, and loads at least L cost at most H n over H L times OPT. This work uses repeated-squaring boundaries one, four, sixteen, two hundred fifty-six, and sixty-five thousand five hundred thirty-six, continuing as needed up to n. Every such range costs at most ten times OPT.}
  \label{fig:scale-ladder}
\end{figure}

\paragraph{Our new idea.}
Our analysis uses a new bound on the cost of edges in a given load range, where an edge's \emph{load} is its number of users in a suitably chosen Nash equilibrium. We use it in the \emph{load-range decomposition} in \cref{fig:scale-ladder}. The bounds use the harmonic numbers $H_0=0$ and $H_k=\sum_{j=1}^k1/j$ for $k\ge1$.

These analyses use a \emph{potential} function to track changes in a player's payment. When an edge's load rises from $k-1$ to $k$, the new user pays $c_e/k$. We give the edge's potential contribution the same increase. Starting from zero at load zero, these increments add up to $c_e+c_e/2+\cdots+c_e/k=c_eH_k$. Summing over edges gives the potential of a path profile $P$,
\begin{equation}
 \Phi(P)=\sum_{e\in E}c_eH_{x_e(P)},
 \label{eq:potential}
\end{equation}
where $x_e(P)$ is the load of $e$.

When one player changes paths and all other paths stay fixed, the potential gains the share they now pay on each edge they start using, and loses the share they previously paid on each edge they leave. On edges used by both paths, their share and the potential contribution stay unchanged. Thus, if the player saves an amount $\delta$ in total, the potential also decreases by $\delta$. A global potential minimizer $P$ is therefore a Nash equilibrium: any switch that lowered a player's payment would lower the potential below its minimum. Fix such a $P$ and write $x_e=x_e(P)$.

Let $P^\star$ assign every player the path to $t$ in the optimal tree $T^\star$. Every used edge of $P$ has $H_{x_e}\ge1$ and therefore contributes at least $c_e$ to $\Phi(P)$, giving $\SC(P)\le\Phi(P)$. Each edge of $P^\star$ has at most $n$ users, so comparing $P$ with $P^\star$ gives the bound of~\cite{AnshelevichEtAl2008}:
\[
 \SC(P)\le\Phi(P)\le\Phi(P^\star)\le H_n\OPT.
\]
Li divides the loads at a threshold $L$. For edges with $x_e\ge L$, dividing their potential contribution by $H_L$ bounds their cost. He bounds the remaining edges by summing one-player deviation inequalities along a tour of $T^\star$, giving the two bounds in row (b).

Our key new bound controls the total potential contribution from edges with fewer than $K$ users. The earlier comparison with $P^\star$ only can give $H_n\OPT$ for this sum. But we will prove that, for every integer $K\ge4$,
\[
 \sum_{e:\,1\le x_e<K}c_eH_{x_e}\le2H_{8K}\OPT.
\]
The harmonic factor now depends on $K$, even when $n$ is much larger. For an integer $1\le L<K$, every edge in $[L,K)$ contributes at least $c_eH_L$ to the displayed sum. Dividing the bound by $H_L$ therefore bounds the total cost of the range by $(2H_{8K}/H_L)\OPT$. \Cref{tab:history} compares the potential bounds and the resulting cost bounds.

\begingroup
\setlength{\intextsep}{7pt plus 2pt minus 2pt}
\captionsetup{skip=6pt}
\begin{table}[H]
 \centering
 \renewcommand{\arraystretch}{1.15}
 \begin{tabular}{@{}l@{\hspace{12pt}}c@{\hspace{12pt}}l@{\hspace{12pt}}c@{}}
 \toprule
 Analysis & \shortstack{Edge-load\\range} & \multicolumn{1}{c}{Potential contribution} & \shortstack{Bound on the cost\\of these edges}\\
 \midrule
 \cite{AnshelevichEtAl2008}
   & $[1,n]$
   & $\displaystyle\sum_{\mathclap{e:\,1\le x_e\le n}}c_eH_{x_e}\le H_n\OPT$
   & $H_n\OPT$\\[10pt]
 Li~\cite{Li2009}
   & $[L,n]$
   & $\displaystyle\sum_{\mathclap{e:\,L\le x_e\le n}}c_eH_{x_e}\le H_n\OPT$
   & $\displaystyle\frac{H_n}{H_L}\OPT$\\[10pt]
  This work
    & $[L,K)$
    & $\displaystyle\sum_{\mathclap{e:\,L\le x_e<K}}c_eH_{x_e}\le 2H_{8K}\OPT$
    & $\displaystyle\frac{2H_{8K}}{H_L}\OPT$\\[5pt]
  \bottomrule
 \end{tabular}
  \caption{Potential bounds and the resulting cost bounds for the indicated edge-load ranges.}
 \label{tab:history}
\end{table}
\endgroup

Applying this cost bound to the ranges $[1,4)$, $[4,16)$, $[16,256)$, and so on gives at most $10\OPT$ per range, since harmonic numbers grow logarithmically. Squaring doubles the logarithm of each endpoint, so only $O(\log\log n)$ ranges are needed.

To prove the new estimate, we will compare $P$ with a random path profile $P^{(K)}$. Since $P$ globally minimizes the potential, every outcome of $P^{(K)}$ has potential at least $\Phi(P)$, so $\Phi(P)\le\mathbb E\Phi(P^{(K)})$. We construct $P^{(K)}$ by combining paths in $T^\star$ with paths from $P$, and prove that
\[
 \mathbb E\Phi(P^{(K)})\le\Phi(P)
 -\frac12\sum_{e:\,1\le x_e<K}c_eH_{x_e}
 +H_{8K}\OPT.
\]
The sum is exactly the contribution we want to bound. Combining the two inequalities cancels $\Phi(P)$: half of this contribution is at most $H_{8K}\OPT$. Multiplying by two gives the new bound.

\FloatBarrier
\paragraph{Overview of the paper.}
\Cref{sec:main} reduces the main theorem to the expected-potential bound in \cref{lem:joint-comparison}. \Cref{sec:construction} constructs the random path profile for this lemma, and \cref{sec:profile-bounds} uses that construction to prove the bound. The appendices give the proofs of the auxiliary lemmas used in these sections.

\paragraph{Related work.}
For some special cases of these games, the price of stability has a constant upper bound. Broadcast instances were studied in~\cite{FiatEtAl2006,LeeLigett2013}. Bil{\`o}, Flammini, and Moscardelli~\cite{BiloEtAl2020} later showed that broadcast games have constant price of stability. Quasi-bipartite multicast instances also have a constant bound~\cite{FreemanEtAl2016}. Mamageishvili, Mihal\'ak, and Montemezzani~\cite{MamageishviliEtAl2014} compare a global potential minimizer with complete profiles that combine optimal-solution paths with one player's original path. Previous work has also bounded the cost of global potential minimizers~\cite{KawaseMakino2013,DisserEtAl2015} and studied how to compute them~\cite{FominEtAl2015}. Our bound applies to all such minimizers; \cref{sec:discussion} discusses the known limitation of this choice.

\FloatBarrier
\section{Preliminaries}
\label{sec:model}

We use the graph, players, path profiles, and optimal tree introduced in \cref{sec:intro}. This section supplies the remaining notation, explains the relation between the potential and Nash equilibria, and fixes a tree-supported global potential minimizer for the proof.

\paragraph{Paths and source occurrences.}
Write $[n]=\{1,\ldots,n\}$. Since several players may have the same source vertex, we distinguish them by associating player $i$ with a \emph{source occurrence} $o_i$ at location $\ell(o_i)=s_i$. Thus three players at one vertex give three occurrences at that vertex. Let $\mathcal O=\{o_1,\ldots,o_n\}$. A player whose source is $t$ may use the empty path.

The \emph{support} of a profile is $\supp(P)=\bigcup_i P_i$, the set of edges used by at least one player. We call a profile \emph{tree-supported} if all its paths lie in one tree. For an edge set $F$, write $c(F)=\sum_{e\in F}c_e$. In particular, $c(T^\star)=\OPT$ and
\begin{equation}
 \SC(P)=c(\supp(P)).
 \label{eq:objectives}
\end{equation}
For each edge and player, the load and payment are
\[
 x_e(P)=|\{i:e\in P_i\}|,\qquad
 C_i(P)=\sum_{e\in P_i}\frac{c_e}{x_e(P)}.
\]
The price of stability is the smallest factor $\alpha\ge1$ for which some Nash equilibrium has cost at most $\alpha\OPT$.

\paragraph{Nash equilibria and the potential.}
Let $P_{-i}$ denote the paths of all players except $i$. If player $i$ replaces $P_i$ by another $s_i$--$t$ path $R_i$, the resulting profile is $(R_i,P_{-i})$. Only this player's path changes, and $C_i(R_i,P_{-i})$ is their payment after the change. Thus $P$ is a Nash equilibrium precisely when
\[
 C_i(P)\le C_i(R_i,P_{-i})
 \quad\text{for every player $i$ and every alternative path $R_i$.}
\]
The potential in \cref{eq:potential} counts the users of each edge through a harmonic number. In the left routing of \cref{fig:stability-example}, edge $s_1t$ has two users and edge $s_1s_2$ has one. The potential is therefore $3H_2+2H_1=13/2$. In the right routing, each used edge has one user, giving $3H_1+3H_1=6$. Thus the switch decreases both player 2's payment and the potential by $1/2$.

In general, when one player changes their path and all other paths stay fixed, their payment and the potential change by exactly the same amount. To see why, consider an edge $e$ that the player starts using. If $k$ players already use it, its contribution to the potential increases by
\[
 c_eH_{k+1}-c_eH_k=\frac{c_e}{k+1},
\]
which is exactly the new user's share of the edge cost. Likewise, if the player leaves an edge used by $k$ players before the change, the potential decreases by $c_e/k$, exactly the share that the player stops paying. Edges used by both the old and new paths have unchanged loads, so this player's payment on them and their potential contribution stay the same. Summing over the affected edges therefore gives the same change in the player's total payment and in the potential. In the notation above, this is the exact identity~\cite{Rosenthal1973,MondererShapley1996}
\begin{equation}
 \Phi(R_i,P_{-i})-\Phi(P)
   =C_i(R_i,P_{-i})-C_i(P).
 \label{eq:potential-change}
\end{equation}

It follows that Nash equilibria are exactly the profiles at which no change by one player decreases the potential.

\Needspace{7\baselineskip}
\begin{corollary}
\label{cor:potential-nash}
Every global minimizer $P$ of the potential $\Phi$ is a Nash equilibrium.
\end{corollary}

\begin{proof}
If a player could lower their payment by changing paths alone, \cref{eq:potential-change} would give a lower potential, contradicting the minimality of $P$.
\end{proof}

Such a minimizer exists because there are finitely many simple-path profiles. We use its stronger property that $\Phi(P)\le\Phi(R)$ for every feasible profile $R$, including profiles in which many players change paths together.

\paragraph{A tree-supported global potential minimizer.}
The following lemma lets us work with a tree while preserving the social cost of any global potential minimizer. Let $E_0=\{e\in E:c_e=0\}$.

\begin{lemma}[Existence of a tree-supported global minimizer]
\label{lem:normalization}
For any global minimizer $\widehat P$ of $\Phi$, there is a global minimizer $P$ whose support is a tree and such that
\begin{equation}
 P_i\setminus E_0=\widehat P_i\setminus E_0\qquad\text{for every player }i.
 \label{eq:incidences}
\end{equation}
Consequently, $\Phi(P)=\Phi(\widehat P)$ and $\SC(P)=\SC(\widehat P)$.
\end{lemma}

The proof is given in \cref{app:normalization}. From now on, fix such a tree-supported global potential minimizer $P$, which is a Nash equilibrium by \cref{cor:potential-nash}. Let $T=\supp(P)$, rooted at $t$. We call $T$ the \emph{Nash tree} and write $x_e=x_e(P)$. Deleting an edge $e$ of $T$ leaves a subtree that does not contain $t$. A player uses $e$ exactly when their source lies in this subtree, so $x_e$ counts its source occurrences.

\section{Proof of the main theorem}
\label{sec:main}

Following the load-range decomposition introduced in \cref{sec:intro}, we first bound the cost of one load range and then add these bounds to prove \cref{thm:main}.

\subsection{Bounding a load range through its potential contribution}
\label{sec:scales}

For integers $1\le L<K$ with $K\ge4$, let
\[
 B[L,K)=\sum_{\substack{e\in T:\;L\le x_e<K}}c_e.
\]
An edge in this range has $H_{x_e}\ge H_L$, so its contribution $c_eH_{x_e}$ to $\Phi(P)$ is at least $H_L$ times its cost. We will bound the total potential contribution from \emph{all} edges below $K$, which includes the entire range $[L,K)$.

\begin{lemma}[Total potential below a load threshold]
\label{lem:prefix}
For every integer $K\ge4$,
\begin{equation}
 \sum_{\substack{e\in T:\;1\le x_e<K}}c_eH_{x_e}\le2H_{8K}\OPT.
 \label{eq:prefix-budget}
\end{equation}
\end{lemma}

This lemma gives a cost bound for the range: sum the lower bound $c_eH_{x_e}\ge c_eH_L$ over the edges in $[L,K)$, and then apply \cref{lem:prefix}. Thus
\begin{equation}
 H_LB[L,K)
 \le\sum_{\substack{e\in T:\;1\le x_e<K}}c_eH_{x_e}
 \le2H_{8K}\OPT.
 \label{eq:range-from-prefix}
\end{equation}
Dividing by $H_L$ yields $B[L,K)\le(2H_{8K}/H_L)\OPT$. We assign edges to ranges using only their loads, so edges in one range need not be connected. This is the range bound stated in \cref{tab:history}.

\begin{proof}[Proof of \cref{thm:main}, using \cref{lem:prefix}]
Divide the positive loads into intervals $I_r=[\tau_r,\tau_{r+1})$, where
\begin{equation}
 \tau_0=1,\qquad \tau_1=4,\qquad
 \tau_{r+1}=\tau_r^2\quad(r\ge1).
 \label{eq:scale-definitions}
\end{equation}
These are $[1,4)$, $[4,16)$, $[16,256)$, and so on. For a later interval $[L,L^2)$, \cref{eq:range-from-prefix} gives
\[
 B[L,L^2)\le\frac{2H_{8L^2}}{H_L}\OPT\le10\OPT.
\]
The last inequality follows from $H_{8L^2}\le5H_L$ for $L\ge4$. The initial interval satisfies $B[1,4)\le2H_{32}\OPT<10\OPT$. Both harmonic-number bounds are proved in \cref{lem:scale-constants}.

For $r\ge1$, the lower endpoint is $\tau_r=2^{2^r}$. Since every edge has load at most $n$, only $O(\log\log n)$ intervals can contain an edge. Each interval costs at most $10\OPT$, as illustrated in the bottom row of \cref{fig:scale-ladder}. The intervals partition all used edges, so adding their costs gives $\SC(P)=O(\log\log n)\OPT$. Finally, $P$ is a Nash equilibrium by \cref{cor:potential-nash}.
\end{proof}

The same cost bound holds for every global potential minimizer: \cref{lem:normalization} gives a tree-supported minimizer with the same social cost, and the argument above applies to any such minimizer.

\subsection{Obtaining the bound from a new path profile}
\label{sec:proof-comparison}

It remains to prove \cref{lem:prefix}. For each integer $K\ge4$, we compare $P$ with a random feasible path profile $P^{(K)}$. Since $P$ globally minimizes the potential, the new profile's expected potential is at least $\Phi(P)$. The following lemma gives an upper bound on the same expectation.

\begin{lemma}[The expected potential of the new profile]
\label{lem:joint-comparison}
For every integer $K\ge4$, there is a random feasible path profile $P^{(K)}$ satisfying
\begin{equation}
 \mathbb E\Phi(P^{(K)})\le
 \Phi(P)-\frac12\sum_{\substack{e\in T:\;1\le x_e<K}}c_eH_{x_e}
       +H_{8K}\OPT.
 \label{eq:expected-profile-comparison}
\end{equation}
\end{lemma}

The sum in \cref{eq:expected-profile-comparison} is exactly the contribution we want to bound in \cref{lem:prefix}. The upper bound subtracts half of this sum from $\Phi(P)$ and adds $H_{8K}\OPT$. \Cref{sec:construction} constructs the profile, and \cref{sec:profile-bounds} proves the upper bound.

\begin{proof}[Proof of \cref{lem:prefix}, using \cref{lem:joint-comparison}]
By global minimality of $P$, the random feasible profile in \cref{lem:joint-comparison} satisfies $\Phi(P)\le\mathbb E\Phi(P^{(K)})$. Substituting this lower bound into \cref{eq:expected-profile-comparison} and cancelling $\Phi(P)$ gives
\[
 \frac12\sum_{\substack{e\in T:\;1\le x_e<K}}c_eH_{x_e}
 \le H_{8K}\OPT.
\]
Multiplying by two proves \cref{eq:prefix-budget}.
\end{proof}

\section{Constructing the new path profile for Lemma~\ref{lem:joint-comparison}}
\label{sec:construction}

To prepare the proof of \cref{lem:joint-comparison}, we construct the random path profile $P^{(K)}$ for a fixed integer threshold $K\ge4$. \Cref{sec:grouping} groups the source occurrences on $T^\star$ and assigns each group a connected subgraph, with no edge shared by two subgraphs. \Cref{sec:threshold-profile} then uses these groups to specify the random representative choices and each player's route, removing loops to obtain simple paths. \Cref{sec:profile-bounds} uses the resulting profile to prove the expected-potential bound in \cref{lem:joint-comparison}.

\subsection{Dividing the optimal tree's source occurrences into groups}
\label{sec:grouping}

Fix an integer $Q\ge1$. We process the optimal tree $T^\star$ from the leaves toward $t$, processing each vertex only after all its children have been processed. At each vertex, some source occurrences will be assigned to completed groups, while the remaining occurrences will be returned to the parent together with a connected subgraph containing their source locations.

Consider the step at a vertex $v$. First take the occurrences located at $v$ in batches of exactly $Q$. Each batch forms one completed group, and its connected subgraph is just $\{v\}$. Keep the fewer than $Q$ local occurrences that remain. Next consider a child $u$. Any groups completed in its branch stay unchanged, and the child returns only the remaining occurrences. These form one collection of fewer than $Q$ occurrences, together with a connected subgraph joining their source locations to $u$. Extend this subgraph to $v$ by adding the edge $uv$. If the child has no remaining occurrences, it returns nothing and we do not add that edge. At a leaf, there are no child collections, so only the occurrences at the leaf need to be processed.

Keep each returned collection together as one item, with its extended subgraph. The local remainder at $v$, if nonempty, forms another item with subgraph $\{v\}$. If these items contain at least $Q$ occurrences in total, combine whole items until their total size first reaches at least $Q$. Set their occurrences aside as one completed group. Its subgraph is the union of the subgraphs belonging to these items. They all contain $v$, so their union is connected. Repeat while the remaining items contain at least $Q$ occurrences.

The items left over now contain fewer than $Q$ occurrences in total. If any remain, combine them into one unfinished group, which we also call an \emph{open group}, together with the union of their subgraphs. This subgraph connects their source locations to $v$. When $v\ne t$, return this group to its parent; the edge from $v$ to its parent will be added when the parent is processed. At the root $t$, any final unfinished group becomes the \emph{residual group} $g_0$. If nothing remains, there is no residual group. All other output groups are called \emph{nonresidual groups}.

\begin{figure}[!htbp]
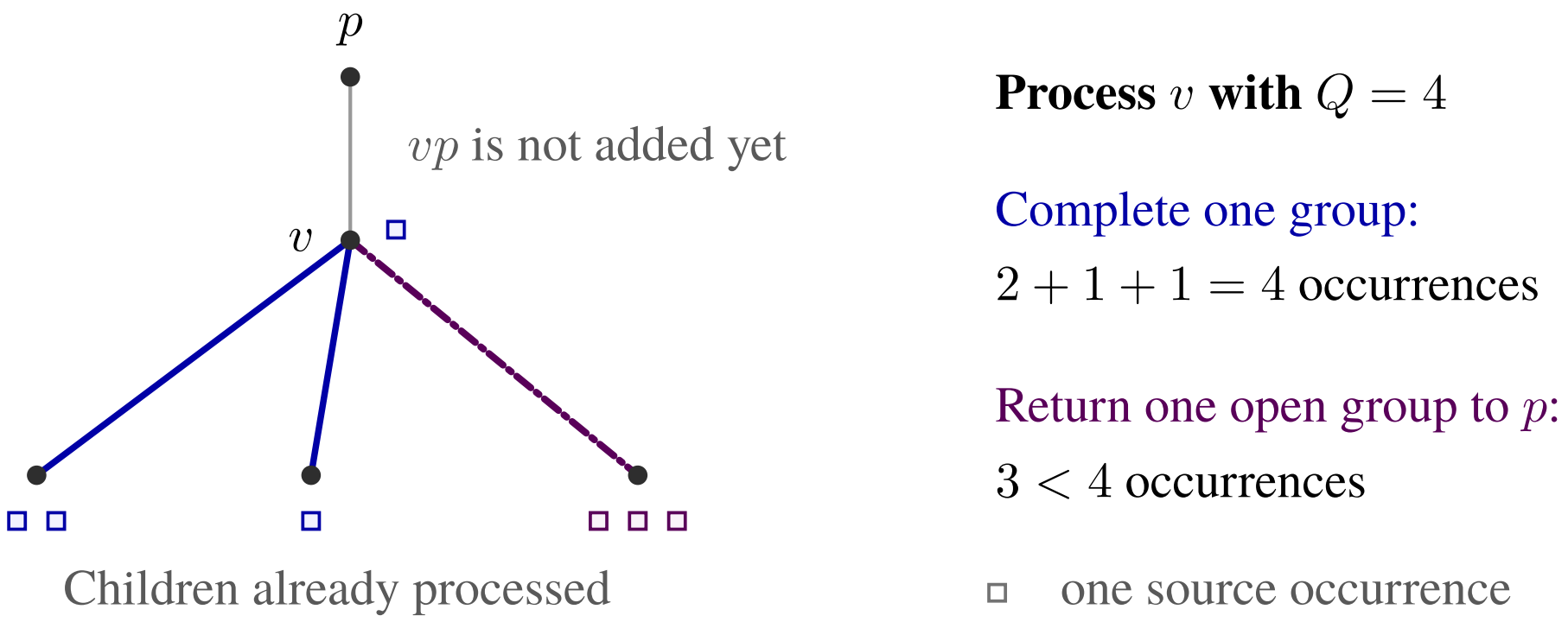

  \centering
  \begin{paperdiagram}[
      x=1cm,y=1cm,every node/.style={font=\normalsize},
      vertex/.style={circle,fill=black!82,inner sep=1.5pt},
      occurrence/.style={rectangle,fill=white,inner sep=1.8pt,line width=.7pt},
      closedocc/.style={occurrence,draw=blue!65!black,fill=blue!5},
      openocc/.style={occurrence,draw=violet!70!black,fill=violet!5},
      tree/.style={draw=black!40,line width=.8pt,line cap=round},
      closed/.style={draw=blue!65!black,line width=1.4pt,line cap=round},
      open/.style={draw=violet!70!black,line width=1.5pt,dash pattern=on 4pt off 1.5pt on .8pt off 1.5pt,line cap=round}
    ]
    \coordinate (p) at (3.3,3.8);
    \coordinate (v) at (3.3,2.55);
    \coordinate (a) at (.9,.75);
    \coordinate (b) at (3.0,.75);
    \coordinate (c) at (5.5,.75);
    \draw[tree] (p)--(v);
    \draw[closed] (a)--(v)--(b);
    \draw[open] (v)--(c);
    \foreach \z in {p,v,a,b,c} \node[vertex] at (\z) {};
    \node[above=3pt] at (p) {$p$};
    \node[left=4pt] at (v) {$v$};
    \node[closedocc] at ($(v)+(.35,.08)$) {};
    \foreach \dx in {-.15,.15} \node[closedocc] at ($(a)+(\dx,-.35)$) {};
    \node[closedocc] at ($(b)+(0,-.35)$) {};
    \foreach \dx in {-.3,0,.3} \node[openocc] at ($(c)+(\dx,-.35)$) {};
    \node[text=black!65] at (3.2,-.15) {Children already processed};
    \node[anchor=west,text=black!65] at (3.6,3.25) {$vp$ is not added yet};
    \node[anchor=west,font=\normalsize\bfseries] at (8.1,3.65) {Process $v$ with $Q=4$};
    \node[anchor=west,text=blue!65!black] at (8.1,2.75) {Complete one group:};
    \node[anchor=west] at (8.1,2.2) {$2+1+1=4$ occurrences};
    \node[anchor=west,text=violet!70!black] at (8.1,1.25) {Return one open group to $p$:};
    \node[anchor=west] at (8.1,.7) {$3<4$ occurrences};
    \node[occurrence,draw=black!55] at (8.25,-.15) {};
    \node[anchor=west,text=black!65] at (8.6,-.15) {one source occurrence};
  \end{paperdiagram}
  \caption{Processing one vertex in the grouping procedure.}
  \Description{A single partial tree shows the result of processing v after its three children. With Q equal to four, the two occurrences in the left child, one in the middle child, and one at v form the blue completed group. The three occurrences in the right child remain in the purple open group, whose associated subgraph reaches v. The gray parent edge vp is not yet added. A key to the right records the two group sizes.}
  \label{fig:bottom-up-close}
\end{figure}

For each output group $g$, write $R_g$ for the connected subgraph assembled with it. A group completed entirely at one vertex has just that vertex as its associated subgraph. \Cref{fig:bottom-up-close} shows one step with $Q=4$. The child collections of sizes two and one join the occurrence at $v$ to form a completed group of size four. The collection of size three remains unfinished and is returned to the parent. Its subgraph reaches $v$; the edge from $v$ to its parent has not yet been added.

The procedure never splits an item received from a child. Once a group is complete, none of its occurrences or edges is passed farther toward the root. In particular, the edge from a child to its parent stays with that child's returned item until the item belongs to a completed or residual group. It therefore cannot be assigned to two output subgraphs. For a group formed by merging items, its size is below $Q$ just before the last item is added. That last item also has size below $Q$, so the completed group has fewer than $2Q$ occurrences. Groups formed entirely at one vertex have size exactly $Q$.

The same procedure applies to any finite tree $S\subseteq G$ rooted at $t$, with any finite set of source occurrences located on $S$. Let $\mathcal G$ denote the output groups, and write $\ell(g)=\{\ell(o):o\in g\}$ for their source locations. For a connected subgraph $R$, write $c(R)=c(E(R))$ for the total cost of its edges.

\begin{lemma}[Groups with edge-disjoint connected subgraphs]
\label{lem:grouping}
The procedure partitions the source occurrences on $S$ into groups $\mathcal G$. Every nonresidual group has $Q\le |g|<2Q$. There is at most one residual group $g_0$, with $|g_0|<Q$ and $t\in V(R_{g_0})$. Each $R_g$ is a connected subgraph of $S$, and
\[
 \ell(g)\subseteq V(R_g),\qquad
 E(R_g)\cap E(R_h)=\varnothing\quad(g\ne h).
\]
Consequently, $\sum_{g\in\mathcal G}c(R_g)\le c(S)$.
\end{lemma}

We prove \cref{lem:grouping} in \cref{app:grouping}. The subgraphs may share vertices. Different source occurrences at the same vertex may also belong to different groups. Applied to $S=T^\star$, the lemma gives subgraphs of total cost at most $\OPT$.

\subsection{Constructing random paths from the two trees}
\label{sec:threshold-profile}

We now use the groups from \cref{sec:grouping} to construct a new path profile. We will compare its potential with $\Phi(P)$ to bound the total contribution from Nash-tree edges used by fewer than $K$ players. Recall that $P$ globally minimizes the potential and is supported on the Nash tree $T$, while $T^\star$ is the optimal tree.

First consider the groups constructed with a parameter $Q$. In a nonresidual group $g$, choose one source occurrence uniformly at random. Call its player $p_g$ the group's \emph{representative}. Make these choices independently for different groups.

Each player $i$ in $g$ first travels inside $R_g$ in the optimal tree $T^\star$ to $s_{p_g}$ and then follows the representative's original path $P_{p_g}$ in the Nash tree $T$ to $t$. We call the first part a \emph{local segment} and the second a \emph{copied tail}. Repeat this rule for every player in every nonresidual group. Thus one choice of representatives determines all of these routes together.

\begin{figure}[!htbp]
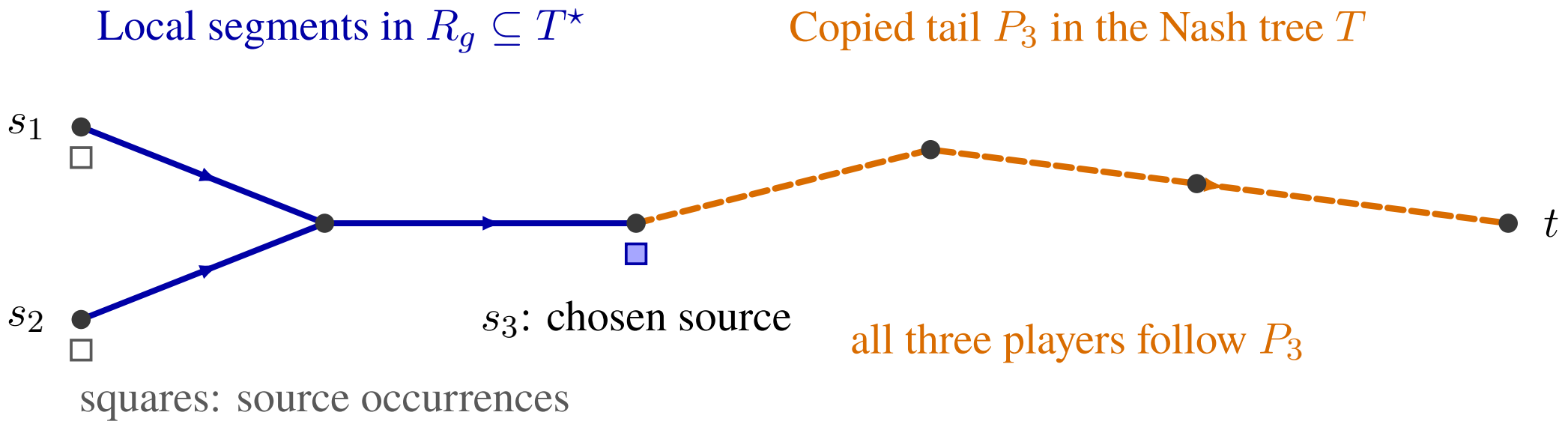

  \centering
  \begin{paperdiagram}[
      x=1cm,y=1cm,
      every node/.style={font=\scriptsize},
      vertex/.style={circle,fill=black!78,inner sep=1.7pt},
      occurrence/.style={rectangle,draw=black!65,fill=white,
        line width=.7pt,minimum size=5pt,inner sep=0pt},
      selected/.style={occurrence,draw=blue!65!black,fill=blue!35},
      local/.style={draw=blue!65!black,line width=1.5pt,line cap=round,
        postaction={decorate},decoration={markings,
        mark=at position .58 with {\arrow{Latex[length=2mm,width=1.3mm]}}}},
      copied/.style={draw=orange!85!black,line width=1.6pt,
        dash pattern=on 4pt off 2pt,line cap=round,postaction={decorate},
        decoration={markings,
        mark=at position .68 with {\arrow{Latex[length=2mm,width=1.3mm]}}}}
    ]
    \coordinate (sone) at (.5,1.80);
    \coordinate (stwo) at (.5,.10);
    \coordinate (u) at (2.65,.95);
    \coordinate (sthree) at (5.40,.95);
    \coordinate (a) at (8.00,1.60);
    \coordinate (b) at (10.35,1.30);
    \coordinate (t) at (13.10,.95);
    \draw[local] (sone)--(u);
    \draw[local] (stwo)--(u);
    \draw[local] (u)--(sthree);
    \draw[copied] (sthree)--(a)--(b)--(t);
    \foreach \p in {sone,stwo,u,sthree,a,b,t}
      \node[vertex] at (\p) {};
    \node[left=5pt] at (sone) {$s_1$};
    \node[left=5pt] at (stwo) {$s_2$};
    \node[right=5pt] at (t) {$t$};
    \node[occurrence] at ($(sone)+(0,-.27)$) {};
    \node[occurrence] at ($(stwo)+(0,-.27)$) {};
    \node[selected] at ($(sthree)+(0,-.27)$) {};
    \node[anchor=north,align=center] at (5.40,.40)
      {$s_3$: chosen source};
    \node[align=center,text=blue!65!black] at (2.80,2.65)
      {Local segments in $R_g\subseteq T^\star$};
    \node[align=center,text=orange!85!black] at (9.30,2.65)
      {Copied tail $P_3$ in the Nash tree $T$};
    \node[text=black!65,anchor=north] at (2.65,-.40)
      {squares: source occurrences};
    \node[text=orange!85!black,anchor=north] at (9.30,.20)
      {all three players follow $P_3$};
  \end{paperdiagram}
  \caption{New routes through one chosen representative.}
  \Description{A group contains one player at each of three sources. Player 3 is selected, marked by a filled square. The two blue branches merge and lead players 1 and 2 to source s3 in the optimal tree. All three players then follow the same orange path P3 in the Nash tree to the sink. The layout reads from the local segments on the left to the shared tail on the right. The graph is undirected; arrows show travel direction.}
  \label{fig:raw-walk-parts}
\end{figure}

\Cref{fig:raw-walk-parts} illustrates this rule with $Q=3$ and a group of three players. Players 1 and 2 travel to $s_3$ along the blue segments, while player 3 needs no local segment. All three then use the same orange path $P_3$. The arrows indicate the direction of travel.

For the bound at an integer threshold $K\ge4$, we use this rule with $Q=4K$. Every occurrence in a nonresidual group is selected with probability $1/|g|\le1/Q$. An edge of $T$ is copied only if one of its original users is selected as a representative. Bounding the selection probability of each occurrence will therefore help us bound how often an edge with few original users is copied.

The residual group $g_0$, if present, has fewer than $Q$ members, so uniform selection within this group would give each occurrence a larger probability. We instead use the fact that $R_{g_0}$ contains $t$: every member follows the unique path to $t$ inside $R_{g_0}$. This entire path is a local segment, and the group copies no tail. Thus we choose representatives only for nonresidual groups, and every source occurrence is selected with probability at most $1/Q$. We call the choices for all nonresidual groups together a \emph{representative selection}.

Joining a local segment to a copied tail may produce a walk that visits the same vertex more than once. Whenever this happens, remove the part of the walk between two visits to that vertex. Repeat according to one fixed rule until no vertex is repeated. The result is a simple path with the same endpoints. This operation, called \emph{loop erasure}, only removes edge traversals. Apply it to every player's walk, and let $P^{(K)}$ be the resulting random path profile. \Cref{app:profile} specifies this rule and proves feasibility.

This completes the construction of $P^{(K)}$. We now prove that it satisfies the expected-potential bound in \cref{lem:joint-comparison}.

\section{Proving Lemma~\ref{lem:joint-comparison} using the construction in Section~\ref{sec:construction}}
\label{sec:profile-bounds}

We prove \cref{lem:joint-comparison} for the random profile $P^{(K)}$ constructed in \cref{sec:construction}. The required upper bound has three parts: the original potential $\Phi(P)$, a saving on edges of $T$ with fewer than $K$ users, and an added contribution from the local segments in $T^\star$. We first separate the local segments from the copied tails. We then bound their contributions in turn and combine the two bounds.

\subsection{Separating the two parts of the paths}
\label{sec:edge-counts}

Return to the profile $P$ fixed in \cref{sec:model}, and fix an arbitrary integer threshold $K\ge4$ with $Q=4K$. Both parts of a new walk may use the same edge, and loop erasure may remove traversals. We therefore count the local segments and copied tails before loop erasure.

Let $L_i$ be player $i$'s local segment, and let $\mathcal G^+$ be the set of nonresidual groups. Each $g\in\mathcal G^+$ selects a representative $p_g$, while players in the residual group use only local segments. For each edge $f$, define
\[
 A_f=\sum_{i=1}^n\ind[f\in L_i],\qquad
 D_f=\sum_{g\in\mathcal G^+}|g|\,\ind[f\in P_{p_g}],
\]
where $\ind[\mathcal E]$ is one if the event $\mathcal E$ occurs and zero otherwise. Thus $A_f$ counts local segments using $f$. In the definition of $D_f$, a group contributes $|g|$ if its representative's path uses $f$, because all $|g|$ members copy that path. Hence $D_f$ counts copied tails using $f$. Both counts depend on the representative choices. If one player's walk uses $f$ in both parts, both traversals are counted.

\begin{lemma}[Feasibility and edge counts]
\label{lem:profile-feasibility}
For every representative selection, $P^{(K)}$ is feasible and $x_f(P^{(K)})\le A_f+D_f$ for all $f\in E$.
\end{lemma}

The fixed loop-erasure rule and a proof of \cref{lem:profile-feasibility} are given in \cref{app:profile}. Loop erasure can only delete traversals, which explains the inequality. Since harmonic numbers increase with their index, the contribution of $f$ to the new potential is at most $c_fH_{A_f+D_f}$. We can further bound this by $c_fH_{A_f}+c_fH_{D_f}$. Indeed, $H_{a+b}\le H_a+H_b$ for nonnegative integers $a,b$: the last $b$ summands of $H_{a+b}$ are no larger than the corresponding summands of $H_b$. Summing over all edges, and using the fact that copied tails use only edges of $T$, gives
\begin{equation}
 \Phi(P^{(K)})\le\sum_{f\in E}c_fH_{A_f}+\sum_{e\in T}c_eH_{D_e}.
 \label{eq:two-part-upper-bound}
\end{equation}
Even when the two sums include the same edge, counting its two kinds of traversal separately gives an upper bound. This bound also remains valid when loop erasure removes some traversals.

We compare the copied-tail sum with the original potential $\Phi(P)=\sum_{e\in T}c_eH_{x_e}$. On each edge with $x_e<K$, we need its expected copied-tail term to be at most half of $c_eH_{x_e}$. On every other edge of $T$, we need that term to be at most $c_eH_{x_e}$. Together, these bounds subtract half of the original contribution from edges below the threshold. The local-segment sum is the extra contribution from the players' paths inside $T^\star$; we need to bound it by $H_{8K}\OPT$. The next two subsections establish these bounds.

\subsection{The optimal tree bounds the local segments}
\label{sec:local-segments}

\begin{figure}[!htbp]
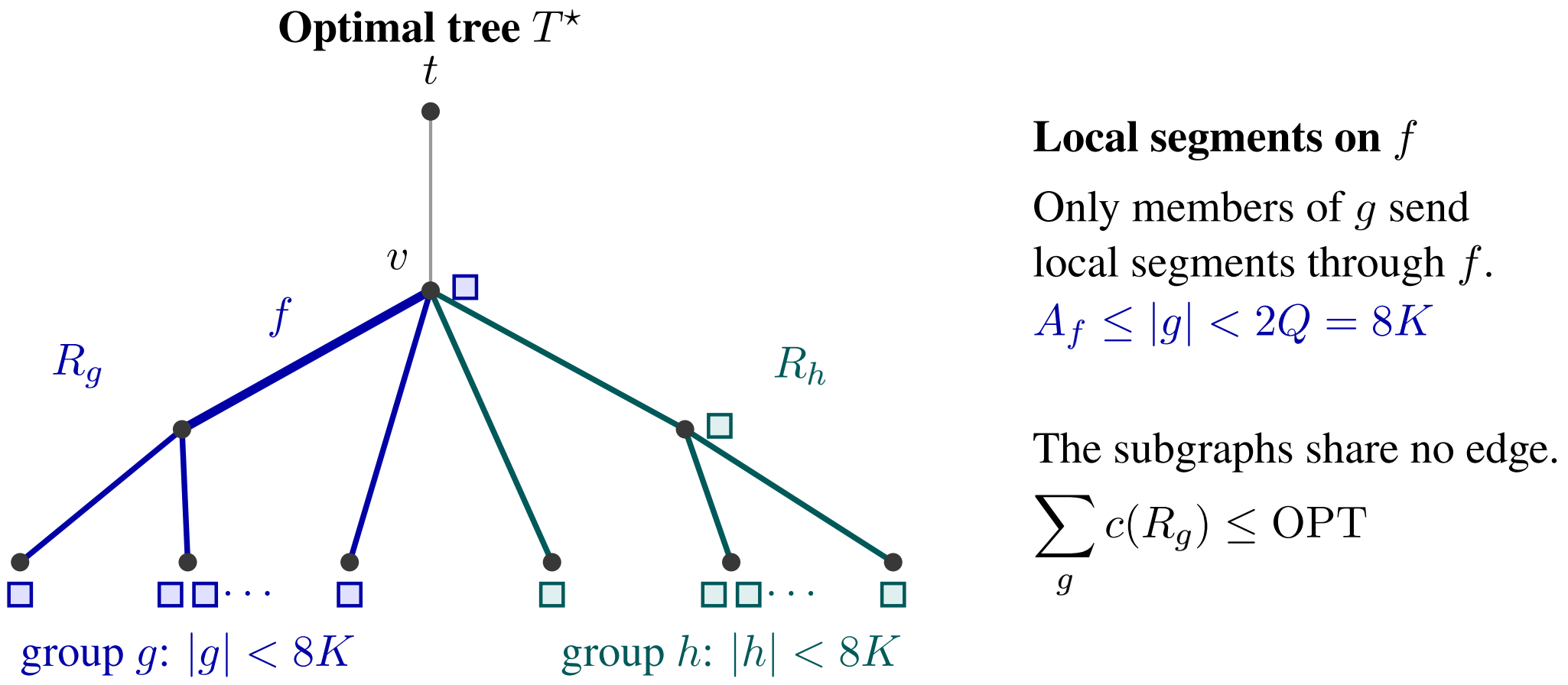

  \centering
  \begin{paperdiagram}[
      x=1cm,y=1cm,every node/.style={font=\normalsize},
      vertex/.style={circle,fill=black!78,inner sep=1.6pt},
      tree/.style={draw=black!40,line width=.8pt,line cap=round},
      groupg/.style={draw=blue!65!black,line width=1.4pt,line cap=round},
      grouph/.style={draw=teal!70!black,line width=1.4pt,line cap=round},
      occurrence/.style={rectangle,minimum size=5.5pt,inner sep=0pt,line width=.85pt},
      gsource/.style={occurrence,draw=blue!65!black,fill=blue!12},
      hsource/.style={occurrence,draw=teal!70!black,fill=teal!12},
      note/.style={anchor=west,inner sep=0pt}
    ]
    \node[font=\bfseries] at (3.8,4.5) {Optimal tree $T^\star$};
    \coordinate (t) at (3.8,3.8);
    \coordinate (v) at (3.8,2.25);
    \coordinate (a) at (1.65,1.05);
    \coordinate (b) at (6.0,1.05);
    \coordinate (aone) at (.25,-.1);
    \coordinate (atwo) at (1.7,-.1);
    \coordinate (athree) at (3.1,-.1);
    \coordinate (bone) at (4.85,-.1);
    \coordinate (btwo) at (6.4,-.1);
    \coordinate (bthree) at (7.8,-.1);
    \draw[tree] (t)--(v);
    \draw[groupg,line width=2.2pt] (v)--(a);
    \draw[groupg] (aone)--(a)--(atwo) (v)--(athree);
    \draw[grouph] (v)--(b) (v)--(bone) (btwo)--(b)--(bthree);
    \foreach \z in {t,v,a,b,aone,atwo,athree,bone,btwo,bthree}
      \node[vertex] at (\z) {};
    \node[above=3pt] at (t) {$t$};
    \node[above left=2pt] at (v) {$v$};
    \node[text=blue!65!black] at (2.5,2.02) {$f$};
    \node[text=blue!65!black] at (.75,1.6) {$R_g$};
    \node[text=teal!70!black] at (7.0,1.6) {$R_h$};
    \node[gsource] at ($(v)+(.3,.03)$) {};
    \node[hsource] at ($(b)+(.3,.03)$) {};
    \foreach \z in {aone,athree} \node[gsource] at ($(\z)+(0,-.28)$) {};
    \node[gsource] at ($(atwo)+(-.15,-.28)$) {};
    \node[gsource] at ($(atwo)+(.15,-.28)$) {};
    \node[text=blue!65!black] at ($(atwo)+(.55,-.28)$) {$\cdots$};
    \foreach \z in {bone,bthree} \node[hsource] at ($(\z)+(0,-.28)$) {};
    \node[hsource] at ($(btwo)+(-.15,-.28)$) {};
    \node[hsource] at ($(btwo)+(.15,-.28)$) {};
    \node[text=teal!70!black] at ($(btwo)+(.55,-.28)$) {$\cdots$};
    \node[text=blue!65!black] at (1.7,-.9) {group $g$: $|g|<8K$};
    \node[text=teal!70!black] at (6.4,-.9) {group $h$: $|h|<8K$};
    \node[note,font=\bfseries] at (9.0,3.55) {Local segments on $f$};
    \node[note,align=left] at (9.0,2.7)
      {Only members of $g$ send\\local segments through $f$.};
    \node[note,text=blue!65!black] at (9.0,1.95) {$A_f\le |g|<2Q=8K$};
    \node[note] at (9.0,.85) {The subgraphs share no edge.};
    \node[note] at (9.0,.05) {$\displaystyle\sum_g c(R_g)\le\OPT$};
  \end{paperdiagram}
  \caption{Bounding local segments on the optimal tree. Only group $g$ can send local segments through $f$. The two colored subgraphs share the vertex $v$ but no edge. Squares mark source occurrences; dots indicate omitted occurrences.}
  \Description{A rooted optimal tree has two branching colored subgraphs that meet at a vertex v. The blue subgraph R g contains a highlighted edge f; the teal subgraph R h shares v but no edge. Source-occurrence squares at the vertices have the color of their group, with ellipses for omitted occurrences. Only members of g can use f in a local segment, so A f is at most the group size, which is less than eight K. The total edge cost of all group subgraphs is at most OPT.}
  \label{fig:local-segment-load}
\end{figure}

Every local segment stays inside its group's connected subgraph $R_g$ in the optimal tree $T^\star$. As illustrated in \cref{fig:local-segment-load}, these subgraphs may meet at a vertex, but they share no edge. Thus, on an edge $f\in R_g$, all local segments come from players in $g$, and $A_f\le |g|<2Q=8K$. The residual group also satisfies this bound: it has fewer than $Q$ members, and their paths stay inside $R_{g_0}$. We obtain the following bound for any integer threshold $K\ge4$.

\begin{lemma}[Contribution of the local segments]
\label{lem:local-connections}
Every representative selection satisfies
\begin{equation}
 \sum_{f\in E}c_fH_{A_f}\le H_{8K}\OPT.
 \label{eq:component-budget}
\end{equation}
\end{lemma}

\begin{proof}[Proof of \cref{lem:local-connections}]
Every edge belongs to at most one associated subgraph $R_g$. If $f\in R_g$, only the $|g|<2Q$ players whose occurrences belong to $g$ can use $f$ in a local segment. Thus $A_f<2Q$ whenever it is positive. Edge-disjointness and \cref{lem:grouping} give
\[
 \sum_{f\in E}c_fH_{A_f}
 \le H_{2Q}\sum_{g\in\mathcal G}c(R_g)
 \le H_{2Q}\OPT=H_{8K}\OPT.
\]
The estimate holds for each representative selection; no averaging is needed for the local segments.
\end{proof}

\subsection{Random representatives reduce the contribution of copied tails}
\label{sec:copied-tails}

We now compare the copied-tail sum $\sum_{e\in T}c_e\mathbb EH_{D_e}$ with the original potential $\Phi(P)=\sum_{e\in T}c_eH_{x_e}$. In fact, we need no increase on any edge of $T$, and a decrease of at least one half on every edge with $x_e<K$.

We first count the copies contributed by each group, and then sum over all groups. The following argument applies to any integer threshold $K\ge4$.

\begin{figure}[!htbp]
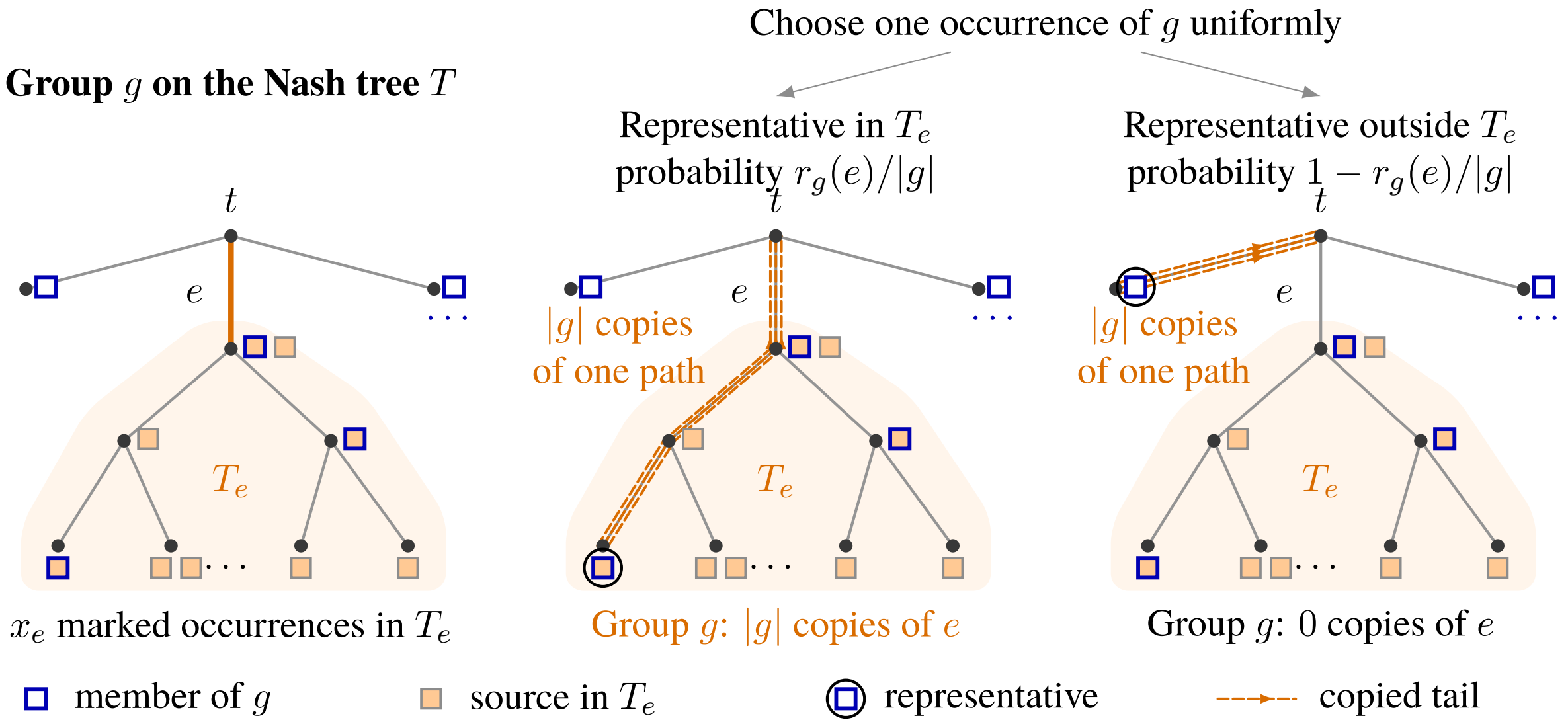

  \centering
  \begin{paperdiagram}[
      x=1cm,y=1cm,every node/.style={font=\normalsize},
      vertex/.style={circle,fill=black!78,inner sep=1.35pt},
      tree/.style={draw=black!42,line width=.8pt,line cap=round},
      occurrence/.style={rectangle,draw=black!45,fill=white,
        minimum size=5.5pt,inner sep=0pt,line width=.7pt},
      member/.style={occurrence,draw=blue!70!black,line width=1.1pt},
      marked/.style={fill=orange!42},
      copied/.style={draw=orange!85!black,line width=.75pt,
        dash pattern=on 3pt off 1.3pt,line cap=round,line join=round,
        postaction={decorate},decoration={markings,
        mark=at position .74 with {\arrow{Latex[length=1.5mm,width=1mm]}}}}
    ]
    \node[font=\bfseries] at (2.25,4.65) {Group $g$ on the Nash tree $T$};
    \node at (10.4,5.25) {Choose one occurrence of $g$ uniformly};
    \draw[black!45,-{Latex[length=1.8mm]}]
      (9.45,4.99)--(7.7,4.55);
    \draw[black!45,-{Latex[length=1.8mm]}]
      (11.35,4.99)--(13.15,4.55);
    \node at (7.7,4.23) {Representative in $T_e$};
    \node at (7.7,3.76) {probability $r_g(e)/|g|$};
    \node at (13.15,4.23) {Representative outside $T_e$};
    \node at (13.15,3.76) {probability $1-r_g(e)/|g|$};

    \foreach \panel/\shift in {0/0,1/5.45,2/10.9} {
      \begin{scope}[shift={(\shift,0)}]
        \path[fill=orange!8,rounded corners=5pt]
          (.15,-.4)--(4.4,-.4)--(4.4,.35)--(3.6,1.55)
          --(2.5,2.3)--(1.95,2.3)--(.8,1.4)--(.15,.25)--cycle;
        \coordinate (t) at (2.25,3.15);
        \coordinate (v) at (2.25,2.02);
        \coordinate (a) at (1.18,1.1);
        \coordinate (b) at (3.25,1.1);
        \coordinate (aone) at (.52,.05);
        \coordinate (atwo) at (1.65,.05);
        \coordinate (bone) at (2.95,.05);
        \coordinate (btwo) at (4.02,.05);
        \coordinate (outsideleft) at (.2,2.62);
        \coordinate (outsideright) at (4.28,2.62);
        \draw[tree] (outsideleft)--(t)--(outsideright)
          (t)--(v) (v)--(a) (v)--(b)
          (aone)--(a)--(atwo) (bone)--(b)--(btwo);
        \ifnum\panel=0
          \draw[orange!85!black,line width=1.6pt] (t)--(v);
        \fi
        \ifnum\panel=1
          \foreach \offset in {-.055,0,.055}
            \draw[copied]
              ($(aone)+(\offset,0)$)--($(a)+(\offset,0)$)
              --($(v)+(\offset,0)$)--($(t)+(\offset,0)$);
        \fi
        \ifnum\panel=2
          \foreach \offset in {-.055,0,.055}
            \draw[copied]
              ($(outsideleft)+(0,\offset)$)--($(t)+(0,\offset)$);
        \fi
        \foreach \z in {t,v,a,b,aone,atwo,bone,btwo,outsideleft,outsideright}
          \node[vertex] at (\z) {};
        \node[above=3pt] at (t) {$t$};
        \node[left=4pt] at (2.25,2.57) {$e$};
        \node[text=orange!85!black] at (2.25,.7) {$T_e$};
        \node[member,marked] at ($(v)+(.24,.02)$) {};
        \node[occurrence,marked] at ($(v)+(.54,.02)$) {};
        \node[occurrence,marked] at ($(a)+(.24,.02)$) {};
        \node[member,marked] at ($(b)+(.24,.02)$) {};
        \node[member,marked] at ($(aone)+(0,-.22)$) {};
        \node[occurrence,marked] at ($(atwo)+(-.1,-.22)$) {};
        \node[occurrence,marked] at ($(atwo)+(.2,-.22)$) {};
        \node at ($(atwo)+(.58,-.22)$) {$\cdots$};
        \node[occurrence,marked] at ($(bone)+(0,-.22)$) {};
        \node[occurrence,marked] at ($(btwo)+(0,-.22)$) {};
        \node[member] at ($(outsideleft)+(.2,.02)$) {};
        \node[member] at ($(outsideright)+(.2,.02)$) {};
        \node[text=blue!70!black] at ($(outsideright)+(.17,-.3)$) {$\cdots$};
        \ifnum\panel=1
          \draw[black,line width=.8pt]
            ($(aone)+(0,-.22)$) circle[radius=5.3pt];
          \node[text=orange!85!black,align=center] at (.68,2.02)
            {$|g|$ copies\\of one path};
        \fi
        \ifnum\panel=2
          \draw[black,line width=.8pt]
            ($(outsideleft)+(.2,.02)$) circle[radius=5.3pt];
          \node[text=orange!85!black,align=center] at (.68,2.02)
            {$|g|$ copies\\of one path};
        \fi
      \end{scope}
    }
    \node at (2.25,-.76) {$x_e$ marked occurrences in $T_e$};
    \node[text=orange!85!black] at (7.7,-.76) {Group $g$: $|g|$ copies of $e$};
    \node at (13.15,-.76) {Group $g$: $0$ copies of $e$};

    \node[member] at (.3,-1.48) {};
    \node[anchor=west] at (.55,-1.48) {member of $g$};
    \node[occurrence,marked] at (4.25,-1.48) {};
    \node[anchor=west] at (4.5,-1.48) {source in $T_e$};
    \node[member] at (8.4,-1.48) {};
    \draw[black,line width=.8pt] (8.4,-1.48) circle[radius=5.3pt];
    \node[anchor=west] at (8.65,-1.48) {representative};
    \draw[copied] (12.12,-1.48)--(12.9,-1.48);
    \node[anchor=west] at (13,-1.48) {copied tail};
  \end{paperdiagram}
  \caption{The two outcomes of choosing a representative for one group $g$. The three panels show the same Nash tree. In each outcome, all $|g|$ copied tails follow the orange path from the circled representative to $t$. This path passes through $e$ exactly when the representative lies in $T_e$. Copies are counted before loop erasure; dots omit further source occurrences.}
  \Description{Three panels show the same Nash tree rooted at t, with edge e above the shaded subtree T e. Squares mark source occurrences: blue borders identify members of one nonresidual group g, and orange fill identifies sources in T e. A common uniform selection branches into two outcomes. In the middle panel, the circled representative is at a leaf in T e, and parallel orange dashed strokes follow its tree path up through e to t. In the right panel, the circled representative is on the outside left branch, and all orange strokes follow that branch directly to t without using e. The strokes represent the group's entire collection of coincident copied tails. The probabilities are r g of e divided by the group size and one minus that ratio. The group contributes its size copies of e in the first case and zero in the second, before loop erasure.}
  \label{fig:marked-occurrences}
\end{figure}

Fix $e\in T$, and let $T_e$ be the subtree not containing $t$ after $e$ is deleted from $T$. Mark the source occurrences in $T_e$. These are exactly the occurrences whose players use $e$ in $P$, so there are $x_e$ marked occurrences. For each group $g$, define
\[
 r_g(e)=|\{o_i\in g:s_i\in V(T_e)\}|.
\]
The groups partition the source occurrences, so $\sum_g r_g(e)=x_e$. \Cref{fig:marked-occurrences} shows the representative choice for one nonresidual group $g$. The blue borders identify members of $g$, whose sources can lie both inside and outside $T_e$. In the two right panels, the orange strokes show the $|g|$ copies of the representative's path to $t$. This path uses $e$ exactly when the chosen occurrence is in $T_e$. Thus selecting one of the $r_g(e)$ marked occurrences gives $|g|$ copies of $e$, while selecting an unmarked occurrence gives none.

\begin{lemma}[Copied-tail counts]
\label{lem:tail-traffic}
For every $e\in T$, $D_e$ is either zero or at least $4K$, and
\begin{equation}
 \mathbb ED_e\le x_e,\qquad \Pr[D_e>0]\le\frac{x_e}{4K}.
 \label{eq:tail-two-bounds}
\end{equation}
\end{lemma}

\begin{proof}[Proof of \cref{lem:tail-traffic}]
For a nonresidual group $g$, its representative lies in $T_e$ with probability $r_g(e)/|g|$; if this happens, all $|g|$ members copy $e$. The residual group copies no tail. It follows that
\begin{equation}
 \mathbb ED_e
 =\sum_{g\in\mathcal G^+}|g|\frac{r_g(e)}{|g|}
 \le\sum_{g\in\mathcal G}r_g(e)=x_e.
 \label{eq:mean-tail}
\end{equation}
If $D_e>0$, at least one nonresidual group copies $e$. Since each such group has at least $Q=4K$ members, we have $D_e\ge4K$. Thus $4K\ind[D_e>0]\le D_e$, and taking expectations gives
\begin{equation}
 \Pr[D_e>0]
 \le\frac{\mathbb ED_e}{4K}
 \le\frac{x_e}{4K}.
 \label{eq:rare-hit}
 \qedhere
\end{equation}
\end{proof}

Fix an edge with $1\le x_e<K$, whose contribution to $\Phi(P)$ is $c_eH_{x_e}$. Since $x_e<K$, \cref{lem:tail-traffic} gives $\Pr[D_e>0]\le x_e/(4K)<1/4$. Thus, with probability greater than $3/4$, no copied tail uses $e$. When no copied tail uses $e$, we save the whole original term in the copied-tail comparison. When at least one copied tail uses $e$, we have $D_e\ge4K>x_e$, and the copied-tail term exceeds the original term by $c_e/(x_e+1)+\cdots+c_e/D_e$. These extra summands get smaller as more tails are added, and $\mathbb ED_e\le x_e$ limits how many can appear on average. Thus most choices save all the original summands, while the remaining choices add smaller summands beyond the first $x_e$.

The following lemma turns these facts about copied-tail counts into bounds on their expected harmonic contributions.

\Needspace{8\baselineskip}
\begin{lemma}[A numerical estimate for harmonic terms]
\label{lem:thinning}
Let $Z$ be a nonnegative integer random variable and $k$ a positive integer. If $\mathbb E Z\le k$, then
\begin{equation}
 \mathbb E H_Z\le H_k.
 \label{eq:ordinary-thinning}
\end{equation}
If $\mathbb EZ\le k$, $K\ge4$ is an integer, $1\le k<K$, and $Z$ takes values in $\{0\}\cup\{4K,4K+1,\ldots\}$, then
\begin{equation}
 \mathbb E H_Z\le\frac12H_k.
 \label{eq:half-thinning}
\end{equation}
\end{lemma}

We prove \cref{lem:thinning} in \cref{app:thinning}. Applying its two bounds to the copied-tail counts gives the following corollary.

\begin{corollary}[Expected contribution of copied tails]
\label{cor:tail-harmonic}
The copied tails satisfy
\begin{align}
 \mathbb EH_{D_e}&\le H_{x_e}
 &&\text{for every }e\in T,\label{eq:ordinary-tail-bound}\\
 \mathbb EH_{D_e}&\le\tfrac12H_{x_e}
 &&\text{for every }e\in T\text{ with }1\le x_e<K.\label{eq:low-sharing-tail-bound}
\end{align}
\end{corollary}

\begin{proof}[Proof of \cref{cor:tail-harmonic}]
Take $Z=D_e$ and $k=x_e$. By \cref{lem:tail-traffic}, $\mathbb ED_e\le x_e$ and every positive value of $D_e$ is at least $4K$. Thus the first conclusion of \cref{lem:thinning} applies to every edge of $T$, and the second applies to edges with $x_e<K$.
\end{proof}

\subsection{Combining the two bounds}
\label{sec:global-comparison}

We combine the local-segment and copied-tail bounds using \cref{eq:two-part-upper-bound}. That inequality remains valid when the two parts of a path share an edge or when loop erasure removes traversals.

\begin{proof}[Proof of \cref{lem:joint-comparison}]
By \cref{lem:local-connections}, the local-segment sum is at most $H_{8K}\OPT$ for every representative selection. For copied tails, \cref{cor:tail-harmonic} bounds each edge's expected term by its original term, and by half of that term when $x_e<K$. Hence
\[
 \begin{aligned}
 \sum_{e\in T}c_e\mathbb EH_{D_e}
 &\le \frac12\sum_{\substack{e\in T:\;x_e<K}}c_eH_{x_e}
       +\sum_{\substack{e\in T:\;x_e\ge K}}c_eH_{x_e}\\
 &=\Phi(P)-\frac12\sum_{\substack{e\in T:\;x_e<K}}c_eH_{x_e}.
 \end{aligned}
\]
Taking expectations in \cref{eq:two-part-upper-bound} and adding the local-segment bound $H_{8K}\OPT$ gives \cref{eq:expected-profile-comparison}, as required.
\end{proof}

The argument in \cref{sec:main} now proves \cref{thm:main}.

\FloatBarrier
\section{Discussion}
\label{sec:discussion}

The best known lower bound on the price of stability for undirected multicast games is a constant~\cite{BiloEtAl2013}, while our upper bound is $O(\log\log n)$. Whether the price of stability itself is bounded by a universal constant remains open.

Choosing a global potential minimizer also limits how small a cost bound we can prove. Kawase and Makino~\cite{KawaseMakino2013} construct broadcast instances in which even the cheapest global potential minimizer costs $\Omega(\sqrt{\log\log n})\OPT$. Broadcast games are a special case of multicast games, so a constant bound cannot always be obtained by choosing a global potential minimizer. For this class of equilibria, the remaining gap is between $\Omega(\sqrt{\log\log n})$ and our $O(\log\log n)$ upper bound. Closing this gap, or bounding the cost of equilibria outside this class, would require further ideas.

\FloatBarrier
\appendix

\section{A tree-supported global potential minimizer}
\label{app:normalization}
\label{sec:normalization}

We prove \cref{lem:normalization}, stated in \cref{sec:model}. Recall that $E_0=\{e\in E:c_e=0\}$.

\begin{proof}[Proof of \cref{lem:normalization}]
If $\supp(\widehat P)$ is empty, take $P=\widehat P$ and regard the single root vertex $t$ as a degenerate tree. Otherwise put $\widehat E=\supp(\widehat P)$, and let $\widehat V$ be the endpoints of the edges in $\widehat E$, together with $t$.

\paragraph{Fixed edge lengths.}
For an edge $e\in\widehat E$ and a path $W$ using edges of $\widehat E$, define
\[
 \lambda(e)=\frac{c_e}{x_e(\widehat P)}
 \quad(e\in\widehat E),
 \qquad
 \lambda(W)=\sum_{e\in W}\lambda(e).
\]
Thus $\lambda(e)$ is the current per-user price of $e$, and $\lambda(W)$ is the corresponding length of a path $W$. Suppose player $i$ alone changes from $\widehat P_i$ to an $s_i$--$t$ path $W\subseteq\widehat E$, while all other players keep their paths. Player $i$'s payment after this change satisfies
\begin{equation}
 C_i(W,\widehat P_{-i})
 =\sum_{e\in W\cap\widehat P_i}\lambda(e)
  +\sum_{e\in W\setminus\widehat P_i}
       \frac{c_e}{x_e(\widehat P)+1}
 \le\lambda(W).
 \label{eq:frozen-deviation}
\end{equation}
Since $\widehat P$ is a Nash equilibrium by \cref{cor:potential-nash},
\[
 \lambda(\widehat P_i)=C_i(\widehat P)
 \le C_i(W,\widehat P_{-i})\le\lambda(W).
\]
Hence $\widehat P_i$ is a shortest $s_i$--$t$ path in $\widehat E$ under $\lambda$.

\paragraph{A common shortest-path tree.}
We next choose shortest paths that all lie in one tree. Along a zero-length edge, the distance to $t$ need not decrease. To prevent the chosen edges from forming a cycle, we also use the number of edges on a shortest path.

For every $v\in\widehat V$, let $d(v)$ be the shortest $\lambda$-distance from $v$ to $t$ in $\widehat E$. Among the $v$--$t$ paths of length $d(v)$, let $h(v)$ be the smallest possible number of edges. For each $v\ne t$, choose a path $W_v$ that has length $d(v)$ and exactly $h(v)$ edges. Let $vu$ be its first edge, and let $U_v$ be the remaining $u$--$t$ part.

The suffix $U_v$ has length $d(u)$. To see this, suppose it were longer. Replace it by a shortest $u$--$t$ path. The resulting walk may contain a cycle, so delete any closed subwalks. This cannot increase its length because all edge lengths are nonnegative. We obtain a $v$--$t$ path shorter than $d(v)$, a contradiction.

The suffix $U_v$ also has exactly $h(u)$ edges. Suppose instead that some shortest $u$--$t$ path used fewer edges. Replace $U_v$ by that path, and again delete any closed subwalks. If the resulting $v$--$t$ path has length below $d(v)$, this contradicts the definition of $d(v)$. If its length is $d(v)$, it is a shortest path with fewer than $h(v)$ edges. This contradicts the definition of $h(v)$. Therefore
\[
 d(v)=\lambda(vu)+d(u),
 \qquad
 h(v)=1+h(u).
\]
Orient the chosen edge from $v$ to $u$. The nonnegative integer $h$ decreases by one along every chosen arc. Following the arcs from any vertex must therefore end at the only vertex with $h=0$, namely $t$. Thus the chosen edges connect every vertex to $t$. The same undirected edge cannot be chosen in both directions, because $h$ cannot decrease in both directions. Hence there is one distinct chosen edge for every nonroot vertex, or $|\widehat V|-1$ edges in total. A connected graph with $|\widehat V|-1$ edges is a tree; call it $S\subseteq\widehat E$. Finally, summing $d(v)=\lambda(vu)+d(u)$ along the unique path to $t$ shows that this path has length $d(v)$.

Let $S[s_i,t]$ denote the unique $s_i$--$t$ path in $S$, and set $P_i=S[s_i,t]$. Both $P_i$ and $\widehat P_i$ are shortest $s_i$--$t$ paths under $\lambda$, and therefore
\begin{equation}
 \lambda(P_i)=\lambda(\widehat P_i).
 \label{eq:equal-frozen-length}
\end{equation}

It remains to show that each player uses the same positive-cost edges before and after the path change. The two paths may differ inside a zero-cost part of the support. Changing those edges affects neither the player's payment nor the potential or social cost.

\paragraph{Positive-cost edges are unchanged.}
Suppose $P_i\setminus\widehat P_i$ contains a positive-cost edge $e$. Consider the change in which player $i$ alone replaces $\widehat P_i$ with $P_i$, while all other players keep their paths in $\widehat P$. The edge $e$ then has one additional user. Player $i$'s payment on this edge is strictly smaller than its fixed length:
\[
 \frac{c_e}{x_e(\widehat P)+1}
 <\frac{c_e}{x_e(\widehat P)}=\lambda(e).
\]
Hence \cref{eq:frozen-deviation} is strict for $W=P_i$. Together with \cref{eq:equal-frozen-length}, this would make $P_i$ a profitable deviation, contradicting the Nash equilibrium condition. Therefore every newly used edge has zero cost.

The paths $P_i$ and $\widehat P_i$ have the same total $\lambda$-length. Subtracting the contribution of their common edges from both sides gives
\[
 \sum_{e\in P_i\setminus\widehat P_i}\lambda(e)
 =
 \sum_{e\in\widehat P_i\setminus P_i}\lambda(e).
\]
The previous paragraph shows that every edge on the left has zero cost and hence zero $\lambda$-length. The sum on the right is therefore zero as well. All edge lengths are nonnegative, so every edge in $\widehat P_i\setminus P_i$ has zero $\lambda$-length. Such an edge belongs to $\widehat E$, and hence $\lambda(e)=c_e/x_e(\widehat P)$ with $x_e(\widehat P)>0$. It follows that $c_e=0$. Thus player $i$ neither adds nor removes any positive-cost edge. This proves \cref{eq:incidences}.

Set $T=\supp(P)\subseteq S$. Since every path $P_i$ ends at $t$, their union is connected and is therefore a tree. The set of players using each positive-cost edge is unchanged. Zero-cost edges contribute to neither $\Phi$ nor $\SC$. Therefore $\Phi(P)=\Phi(\widehat P)$ and $\SC(P)=\SC(\widehat P)$.
\end{proof}

\FloatBarrier

\section{Proof of the grouping lemma}
\label{app:grouping}

We verify the guarantees of the procedure in \cref{sec:grouping}. The proof tracks what happens to an occurrence and to an edge as the vertices are processed from the leaves toward the root.

\begin{proof}[Proof of \cref{lem:grouping}]
Each occurrence is either assigned to a completed group or passed toward the root in the open group returned by the current vertex. Once an occurrence is assigned to a completed group, it is never used again. At the root, any remaining occurrences form $g_0$. Thus every occurrence belongs to exactly one output group.

Groups formed entirely at a vertex have size $Q$. When items are merged, a group is completed as soon as its size reaches at least $Q$. Both the size before the last merge and the last item's size are below $Q$, so the completed group has fewer than $2Q$ occurrences. Each vertex returns at most one open group, of size below $Q$, whose associated subgraph reaches that vertex. At the root, this gives at most one residual group, of size below $Q$, whose subgraph contains $t$.

Each associated subgraph is connected and contains its group's source locations by construction. Subgraphs returned from different child branches have no edge in common. The edge from a child to its parent is added only to that child's unique open group. We then combine whole items without splitting their subgraphs. Completed groups are set aside and never reused. Inductively, no edge belongs to the subgraphs of two groups, whether they are already complete or still open. Since the edge costs are nonnegative, their total cost is at most $c(S)$.
\end{proof}

\FloatBarrier
\section{Loop erasure and feasibility}
\label{app:profile}

This appendix specifies the loop-erasure rule used in \cref{sec:threshold-profile} and proves \cref{lem:profile-feasibility}. Fix a representative selection and write $W_i^{(K)}$ for player $i$'s walk. For a player in a nonresidual group, it is the local segment $L_i$ followed by the selected representative's path. For a player in the residual group, it is just the local segment $L_i$ to $t$ inside $R_{g_0}$.

We call $W_i^{(K)}$ the \emph{raw walk}. It may repeat a vertex when a local segment is followed by a copied tail. We remove repeated vertices by one fixed rule. Read the vertices of the raw walk in order, starting at $s_i$, and maintain a sequence of retained vertices. If the next vertex does not yet occur in this sequence, append it. If it already occurs, delete every retained vertex after its previous occurrence. Continue until the whole raw walk has been read. The retained sequence has no repeated vertex and still runs from $s_i$ to $t$. It therefore describes a simple path. This rule only deletes edge traversals. We call it \emph{loop erasure}.

\begin{proof}[Proof of \cref{lem:profile-feasibility}]
Every raw walk $W_i^{(K)}$ starts at $s_i$ and ends at $t$. Deleting a closed subwalk preserves these endpoints and removes edge traversals. When no repeated vertex remains, the walk is a simple $s_i$--$t$ path. Thus $P^{(K)}$ is feasible for every representative selection. Recall that $A_f$ counts local segments using $f$ and $D_f$ counts copied tails using $f$, both before loop erasure. Each local segment and each copied tail is a simple path, so $A_f+D_f$ is the total number of traversals of $f$ in the raw walks. Every use of $f$ after loop erasure comes from one of these traversals. Hence
\[
 x_f(P^{(K)})\le A_f+D_f
 \qquad\text{for every }f\in E.
 \qedhere
\]
\end{proof}

\FloatBarrier
\section{Proof of the harmonic-term estimate}
\label{app:bounds}
\label{app:thinning}

\begin{proof}[Proof of \cref{lem:thinning}]
For this proof, extend the harmonic numbers from nonnegative integers to all real $z\ge0$ by linear interpolation. The successive slopes are $1,1/2,1/3,\ldots$, so the extension is increasing and concave.

Concavity gives $\mathbb EH_Z\le H_{\mathbb EZ}$. Since the extension is increasing and $\mathbb EZ\le k$, we also have $H_{\mathbb EZ}\le H_k$. Therefore
\[
 \mathbb E H_Z\le H_{\mathbb E Z}\le H_k.
\]
This proves \cref{eq:ordinary-thinning}.

Now assume also that $K\ge4$, $k<K$, and every positive value of $Z$ is at least $4K$. We first check that $H_m/m$ is nonincreasing for positive integers $m$. Indeed,
\[
 \frac{H_{m+1}}{m+1}\le\frac{H_m}{m}
 \quad\Longleftrightarrow\quad
 \frac{m}{m+1}\le H_m,
\]
and the latter holds because $H_m\ge1$. Consequently, when $Z>0$ we have $H_Z/Z\le H_{4K}/(4K)$. Since $H_0=0$, the following inequality holds for every possible value of $Z$:
\[
 H_Z\le\frac{H_{4K}}{4K}Z.
\]
Taking expectations and using $\mathbb EZ\le k$ gives
\[
 \mathbb EH_Z\le\frac{kH_{4K}}{4K}.
\]

To compare this with $H_k$, the same monotonicity gives $k/H_k\le K/H_K$. We also have $H_{4K}\le2H_K$: the two successive blocks of harmonic terms satisfy
\[
 H_{4K}-H_K
 =\sum_{j=K+1}^{2K}\frac1j+\sum_{j=2K+1}^{4K}\frac1j
 \le\frac{K}{K+1}+\frac{2K}{2K+1}
 <2\le H_K,
\]
where the last inequality uses $K\ge4$. Combining these bounds yields
\[
 \mathbb EH_Z
 \le\frac{kH_{4K}}{4K}
 \le H_k\frac{H_{4K}}{4H_K}
 \le\frac12H_k,
\]
which proves \cref{eq:half-thinning}.
\end{proof}

\FloatBarrier
\Needspace{10\baselineskip}
\section{The constants in the load-range bound}
\label{app:completion}

The proof of \cref{thm:main} uses the following bounds on harmonic numbers to show that the edges in each repeated-squaring load range have total cost at most $10\OPT$.

\begin{lemma}
\label{lem:scale-constants}
We have $H_{32}<5$. For every integer $L\ge4$, we also have $H_{8L^2}\le5H_L$.
\end{lemma}

\begin{proof}
The estimate $H_m\le1+\ln m$ gives $H_{32}\le1+\ln32<5$. For $L\ge4$, we have $1+\ln8\le3\ln L$. Therefore
\[
 H_{8L^2}\le1+\ln(8L^2)
          \le5\ln L\le5H_L.
\]
This proves both claims.
\end{proof}

\FloatBarrier

\Needspace{7\baselineskip}
\section*{AI methodology}
The authors provided the main intuition behind the proof. Building on this intuition, OpenAI's GPT-5.6 Sol developed core components of the proof, and GPT-6 Astra refined details of the argument. We also used these models to help organize and revise the exposition, prepare explanatory figures, and check mathematical arguments and references. This assistance extended across the abstract, Sections~\ref{sec:intro}--\ref{sec:discussion}, and Appendices~\ref{app:normalization}--\ref{app:completion}. The authors have verified the mathematical arguments and references and take full responsibility for the correctness and originality of the paper.

\bibliographystyle{alphaurl}
\bibliography{references}

\end{document}